\documentclass[
reprint,
aps,
prl,
superscriptaddress
]{revtex4-2}

\usepackage{graphicx}
\usepackage{amsmath}
\usepackage{amssymb}
\usepackage{xcolor}

\begin{document}

\title{Emergent Bifurcation Dynamics in Coupled Auditory Oscillators}

\author{Dzmitry Vaido}
\email{dvaido@ucla.edu}
\affiliation{Department of Physics and Astronomy, University of California, Los Angeles, CA 90025, USA}
\author{Yuttana Roongthumskul}
\affiliation{Department of Physics, Faculty of Science, Chulalongkorn University, Bangkok 10330, Thailand}
\author{Pim van Dijk}
\affiliation{Department of Otorhinolaryngology/Head and Neck Surgery, University of Groningen, University Medical Center Groningen, 9700 AB Groningen, The Netherlands}
\author{Dolores Bozovic}
\affiliation{Department of Physics and Astronomy, University of California, Los Angeles, CA 90025, USA}
\affiliation{California NanoSystems Institute, University of California, Los Angeles, CA 90025, USA}

\date{\today}

\begin{abstract}
Active nonlinear processes underlie the remarkable sensitivity of hearing. We develop a noninvasive framework to probe their dynamics through the entrainment of spontaneous otoacoustic emissions by external tones. Tracking the emission's own spectral peak reveals the bifurcation structure of the active system without isolating the response at the stimulus frequency. We validate the framework in two theoretical models and apply it to recordings from a Tokay gecko and a human ear, identifying signatures consistent with saddle-node on invariant circle and supercritical Andronov--Hopf bifurcations.
\end{abstract}

\maketitle

The auditory system is both extraordinarily sensitive and remarkably robust. At the threshold of hearing, sensory cells are deflected by less than 1~nm~\cite{crawford1985mechanical, howard1988compliance}, a displacement smaller than the amplitude of their thermal fluctuations~\cite{bialek1987physical}. Yet mammalian auditory hair cells do not regenerate~\cite{mcgovern2025hearing}, requiring these exceptionally sensitive cells to withstand decades of mechanical stimulation without degradation. This combination of sensitivity and robustness relies critically on the nonlinearities of the auditory system~\cite{hudspeth2008making, oghalai2004cochlear}. The source of these nonlinearities is the mechanosensitive organelles, which operate near the brink of instability~\cite{martin2000negative, maoileidigh2019bundle, faber2024review}.

\begin{figure*}
\includegraphics[width=\textwidth]{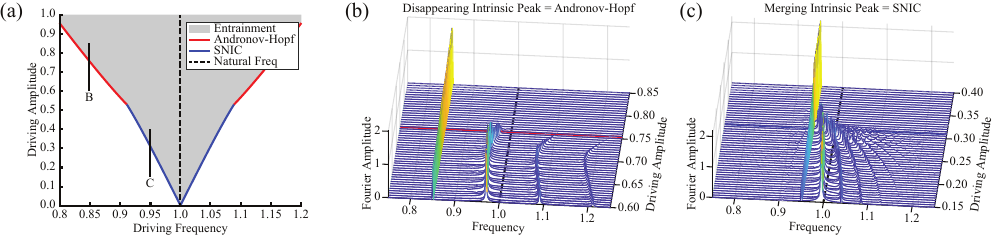}
\caption{\label{fig:HopfEntrain}Different mechanisms of entrainment in the periodically forced Stuart--Landau equation. For all plots, $\mu = 1$, $\omega_0 = 2\pi$, $\alpha = 1$, and $\beta = 0$. (a) The shaded region denotes the entrainment region. Lines B and C indicate the driving parameters used in the panels (b) and (c), respectively. Line B enters the entrainment region through an AH bifurcation, whereas line C crosses a SNIC bifurcation. (b) and (c) The $x$-$z$ plane in each panel shows the Fourier spectrum obtained from a simulation at the corresponding driving amplitude. The red line in (b) and the blue line in (c) indicate the critical amplitudes $a^*$.}
\end{figure*}

Proximity to a theoretical Hopf bifurcation has long been proposed as the organizing principle behind the sensitivity, frequency tuning, and dynamic range of the active ear~\cite{camalet2000auditory, eguiluz2000essential, hudspeth2010critique}. However, direct experimental demonstrations of Hopf bifurcations in hearing mechanics have been restricted almost exclusively to \textit{ex vivo} preparations, primarily using excised sacculus organs from the bullfrog (\textit{Rana catesbeiana})~\cite{martin1999active, martin2000negative} or isolated mammalian cochlear segments~\cite{alonso2025amplification}. Probing these active dynamics \textit{in vivo} and particularly in humans has remained impossible due to the invasive nature of standard mechanical measurements. Many questions also remain about how these nonlinear elements interact to produce the coordinated function of the cochlea~\cite{hudspeth2014integrating, hulst2025marrying}. Recent experimental advances, including optical coherence tomography, have provided new insight into the nonlinear dynamics of localized regions of the cochlea~\cite{olson2020cochlear, olson2025visualizing, alonso2025amplification}. However, no experimental technique currently allows individual hair cells to be resolved in an intact inner ear \textit{in vivo}. One of the principal approaches for probing cochlear dynamics \textit{in vivo} is therefore the measurement of otoacoustic emissions.

Otoacoustic emissions (OAEs) are sounds generated within the inner ear and were first recorded by Kemp in the late 1970s~\cite{kemp1978stimulated, kemp1979evidence}. They can be measured either in response to external acoustic stimulation, as evoked otoacoustic emissions (EOAEs), or in the absence of external stimulation, as spontaneous otoacoustic emissions (SOAEs). Various forms of EOAEs have been used in clinical audiology for decades~\cite{lonsbury1991clinical, dhar2018otoacoustic, glavin2025ins}. However, their use as a tool for studying the underlying nonlinearity remains limited. In conventional measurements, a single microphone is positioned adjacent to the speaker used to deliver the acoustic stimulus. The microphone therefore detects not only emissions originating from the inner ear, but also the direct sound from the speaker and sound scattered by the surrounding bones and soft tissues. Disentangling the cochlear response from this contamination is therefore a significant experimental challenge. Prior approaches to this measurement challenge include the suppression paradigm~\cite{manley2016frequency}, the analysis of SOAE dynamics~\cite{bergevin2015dynamics}, and synchronization of SOAEs to an internally generated $2f_1-f_2$ distortion product, which eliminates the need to deliver a separate acoustic driver through the ear canal~\cite{vandijk1990synchronization}.

In this Letter, we introduce a method for extracting information about the nonlinear structure of the auditory system without requiring the cochlear response to be separated from the stimulus. A typical SOAE spectrum contains one or a few stable peaks at distinct frequencies that persist in the presence of weak external perturbations. Here, we will refer to them as \textit{intrinsic peaks}. Crucially, our analysis does not require the amplitude of the \textit{extrinsic peak} at the driving frequency. Instead, it tracks the intrinsic peak as the drive is varied. Because the analysis tracks spectral components away from the driving frequency, it reduces the influence of direct acoustic contamination and provides a way to probe cochlear nonlinearities \textit{in vivo}. Although we focus here on SOAEs, the approach is more general: it can be used to identify and classify entrainment in noisy nonlinear oscillators when the measured response is superimposed on the drive. We further show, using two cochlear models and measurements from two species, that in the weak-driving limit the characteristic entrainment signatures of an individual oscillator can persist in coupled systems.

To illustrate our methodology, we consider the periodically forced Stuart--Landau equation~\cite{arnold1992ordinary},
\begin{equation}
\frac{dz}{dt} = (\mu + i\omega_0)z - (\alpha + i\beta)|z|^2 z + a e^{i(\omega t + \phi)},
\label{eq:Hopf}
\end{equation}
where $z(t)$ is the complex oscillation amplitude, $\mu$ is the bifurcation parameter with critical value $\mu_c = 0$, and $\omega_0$ is the linear angular frequency of the oscillator. The parameter $\alpha > 0$ (the Landau constant) describes the nonlinear damping that saturates the oscillation amplitude, while $\beta \in \mathbb{R}$ quantifies the degree of nonisochronicity. The parameters $a$, $\omega$, and $\phi \in \mathbb{R}$ denote the amplitude, angular frequency, and phase of the external drive, respectively. In the absence of external forcing and for $\mu > 0$, the system exhibits a stable limit cycle~\cite{arnold1992ordinary} and oscillates at the spontaneous angular frequency $\omega_{\mathrm{sp}}=\omega_0-\beta\mu/\alpha$, which appears in the Fourier spectrum as a single-frequency peak that remains stable under weak external perturbations, analogous to the intrinsic peaks in the SOAE spectra.

\begin{figure*}
\includegraphics{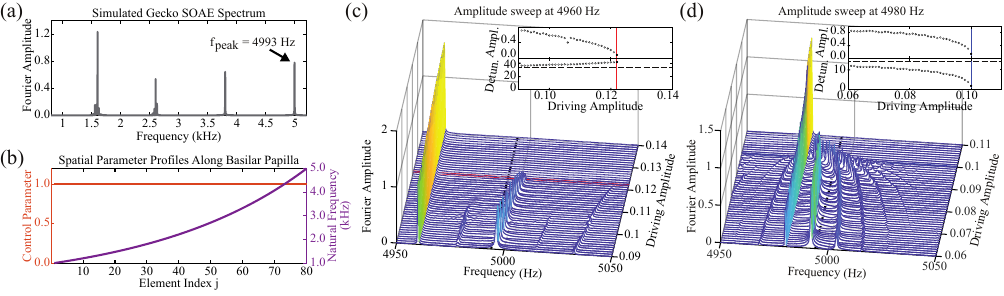}
\caption{\label{fig:Vilfan}(a) SOAE spectrum generated from the model described by Eq.~\eqref{eq:Vilfan}. (b) Spatial distribution of the control parameter $\mu_j$ (orange) and of the natural frequency $f_j=\omega_j/2\pi$ (purple). (c) and (d) The $x$-$z$ plane in each panel shows the Fourier spectrum obtained from a simulation at the corresponding driving amplitude. The dashed black line indicates the nearest intrinsic peak ($f_{\text{peak}} = 4993$~Hz) in the absence of the drive. The insets show the amplitude and detuning of the intrinsic peak as a function of the driving amplitude. The red line in (c) and the blue line in (d) indicate the critical amplitudes $a^*$.}
\end{figure*}

The Stuart--Landau equation is particularly useful as an example of our methodology, because its response to periodic forcing can be calculated analytically~\cite{gambaudo1985perturbation}. We transform into a frame rotating at the driving frequency by writing
\begin{equation}
z(t) = r(t)e^{i[\psi(t)+\omega t + \phi]}.
\end{equation}
This transformation converts Eq.~\eqref{eq:Hopf} into the autonomous system
\begin{align}
\frac{dr}{dt} &= g(r,\psi) = \mu r - \alpha r^3 + a\cos\psi, \\
\frac{d\psi}{dt} &= h(r,\psi) = \Delta - \beta r^2 - \frac{a}{r}\sin\psi,
\end{align}
where $\Delta = \omega_0-\omega$ is the detuning between the linear and driving frequencies. Related amplitude and phase equations can also be derived for the van der Pol oscillator, another model used to describe SOAE synchronization~\cite{vandijk1990synchronization}. The steady-state responses correspond to fixed points $(r^*,\psi^*)$ satisfying
\begin{equation}
g(r^*,\psi^*) = h(r^*,\psi^*) = 0.
\end{equation}
Their stability is determined by the Jacobian
\begin{equation}
J =
\begin{pmatrix}
\frac{\partial g}{\partial r} & \frac{\partial g}{\partial \psi} \\
\frac{\partial h}{\partial r} & \frac{\partial h}{\partial \psi}
\end{pmatrix}_{(r^*,\psi^*)}.
\end{equation}

A saddle-node bifurcation occurs when the determinant of the Jacobian changes sign at a critical point; when this occurs on the invariant circle traced by the drifting phase, it is a saddle-node on an invariant circle (SNIC) bifurcation. In contrast, a supercritical Andronov--Hopf (AH) bifurcation occurs when the trace of the Jacobian passes through zero while its determinant remains positive. The simultaneous vanishing of $\mathrm{Tr}[J]$ and $\mathrm{Det}[J]$ defines a Bogdanov--Takens (BT) bifurcation~\cite{zhang2011periodically, fredrickson2012mode}.

Figure~\ref{fig:HopfEntrain}(a) shows the entrainment diagram for the Stuart--Landau equation for one set of parameters. In parameter space $(f, a)$, the region of 1:1 phase locking between the oscillator and the external drive forms a characteristic wedge known as an Arnold tongue~\cite{arnold1992ordinary, pikovsky2001synchronization}. For any given driving angular frequency $\omega$, there exists a critical drive amplitude $a^*$ at which the system becomes entrained. The tip of the Arnold tongue always intersects the $x$-axis at the spontaneous oscillation frequency, $f_{\mathrm{sp}}=\omega_{\mathrm{sp}}/2\pi=\frac{1}{2\pi}\left(\omega_0-\frac{\beta\mu}{\alpha}\right)$. Increasing $\mu$ sharpens the Arnold tongue and moves the BT bifurcations further apart and away from its tip, while nonzero $\beta$ breaks the symmetry of the tongue. The sign of $\beta$ determines which flank is steeper, with the low-frequency flank steeper when $\beta>0$. For the periodically forced Stuart--Landau equation, the resulting entrainment diagram is unique: the parameters of the underlying equation can be reconstructed from the size and shape of the Arnold tongue.

Notably, however, obtaining the entrainment diagram does not require solving the system analytically. Instead, we can reconstruct it by analyzing the spectra of the system's response to driving at different amplitudes and frequencies, as illustrated in Fig.~\ref{fig:HopfEntrain}. Our protocol consists of amplitude sweeps at fixed driving frequencies. For each sweep, we ask two questions: (i) at what critical amplitude $a^*$ does entrainment occur, and (ii) through what type of bifurcation does the transition take place? For the periodically forced Stuart--Landau equation, the entrained state is purely sinusoidal and therefore contains only a single frequency component. We consequently identify $a^*$ as the onset amplitude at which the intrinsic peak is no longer resolved as a separate peak, and the response is locked to the drive.

Entrainment occurs through either a supercritical AH bifurcation, as shown in Fig.~\ref{fig:HopfEntrain}(b), or a SNIC bifurcation, as shown in Fig.~\ref{fig:HopfEntrain}(c). These two mechanisms produce distinct signatures in Fourier space. At a SNIC bifurcation, the intrinsic peak abruptly collapses onto the extrinsic peak, i.e., the detuning vanishes at the bifurcation. In the rotating frame, the oscillation period diverges as the system approaches the SNIC. The SNIC is therefore an infinite-period bifurcation. Near the SNIC, the phase difference $\psi$ lingers close to the ghost of the saddle-node and advances through rapid $2\pi$ phase slips, whose rate sets the detuning~\cite{pikovsky2001synchronization}. In contrast, at a supercritical AH bifurcation, the intrinsic peak decays continuously while maintaining a finite separation from the extrinsic peak, and vanishes at the transition. In the rotating frame, this corresponds to the amplitude of the spontaneous oscillation continuously approaching zero at the bifurcation, while the detuning remains finite. Here, $\psi$ no longer slips but oscillates about its locked value at a finite frequency, which sets the residual detuning~\cite{pikovsky2001synchronization}. In addition to the intrinsic and extrinsic peaks, the spectrum contains \textit{secondary peaks} corresponding to distortion products between the intrinsic and extrinsic peaks~\cite{avan2013auditory}. These are most naturally understood in the rotating frame, where they appear simply as the higher harmonics of the oscillation waveform. The secondary peaks can become more pronounced near a saddle-node bifurcation, where the oscillator's phase velocity varies strongly around the cycle. Their locations are tied to the intrinsic oscillation and its harmonics, however, so our analysis focuses on the evolution of the intrinsic peak itself.

\begin{figure*}
\includegraphics{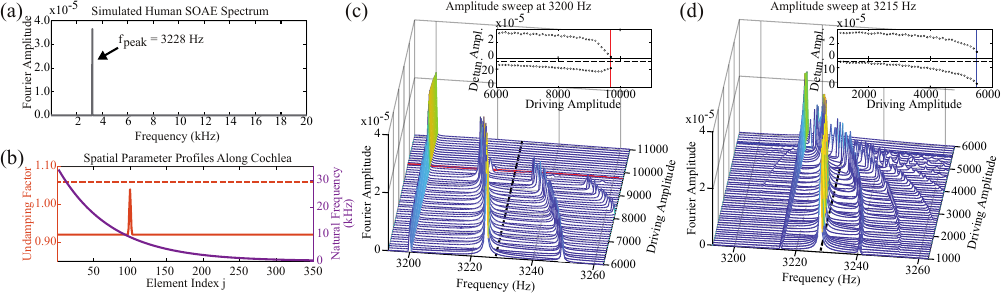}
\caption{\label{fig:Elliott}(a) SOAE spectrum generated from the Elliott model. (b) Spatial distribution of the undamping factor $\gamma_{0,j}$ (orange), with its critical value $\gamma_{0,\text{crit}} \approx 1.06$ (dashed orange line), and of the effective natural frequency (purple). (c) and (d) Same as Figs.~\ref{fig:Vilfan}(c) and \ref{fig:Vilfan}(d), with the intrinsic peak at $f_{\text{peak}} = 3228$~Hz.}
\end{figure*}

We now apply this method to simple models of the auditory system. There are two general mechanisms that allow for the generation of SOAEs: emissions may arise from local active sites within the inner ear~\cite{long1991modeling, talmadge1991spontaneous, vilfan2008frequency, fruth2014active}, or they may emerge globally from the inner ear acting as a resonant cavity~\cite{shera2003mammalian, shera2022whistling, wit2026time}. We use one representative model for each mechanism: the Vilfan--Duke model, in which SOAEs emerge from local interactions among coupled oscillators, and the Elliott model, in which they arise from the dynamics of an active cochlear medium. We first consider the local mechanism using the model introduced by Vilfan and Duke~\cite{vilfan2008frequency}. In this model, each active element $j$, representing either an individual hair cell or a group of coupled hair cells, follows the Stuart--Landau equation, with neighboring elements coupled to one another [Eq.~\eqref{eq:Vilfan} in the End Matter]. We take the time-domain OAE in this model to be the sum of the real parts of the element amplitudes.

To generate spontaneous oscillations, we set $\mu_j>0$ for all elements. By varying the coupling strength, the number of distinct spectral peaks can be controlled, as neighboring oscillators synchronize and form clusters. The results of a simulation are shown in Fig.~\ref{fig:Vilfan}, with the model parameters given in the End Matter. The resulting SOAE spectrum contains four prominent peaks, as shown in Fig.~\ref{fig:Vilfan}(a). We select one of these peaks ($f_{\text{peak}} = 4993$~Hz) for further analysis. Figures~\ref{fig:Vilfan}(c) and~\ref{fig:Vilfan}(d) show amplitude sweeps at two driving frequencies near the selected peak, 4960~Hz and 4980~Hz, respectively. At 4960~Hz, the intrinsic peak shifts away from the drive and its amplitude decreases continuously, with a finite frequency detuning at the transition. This behavior is characteristic of an AH transition. At 4980~Hz, by contrast, the intrinsic peak is pulled toward the driving frequency and merges with it; the detuning vanishes at the transition, as expected for a SNIC.

To demonstrate that our method also applies to globally generated SOAEs, we consider the Elliott model~\cite{elliott2007state}. In this model, each active element $j$ represents a cochlear partition, whose basilar membrane is driven by the ``active pressure'' generated by outer hair cells. This is implemented via an undamping parameter $\gamma_{0,j}$, which multiplies a saturating nonlinearity. The surrounding incompressible fluid mediates interactions among cochlear partitions and couples the cochlea to the passive stapes (oval-window) boundary, whose displacement defines the time-domain OAE. The full model is given in the End Matter.

In this model, $\gamma_{0,j}$ is kept below the critical value $\gamma_{0,\text{crit}} \approx 1.06$ for all $j$, so the individual cochlear partitions do not spontaneously oscillate in the absence of coupling. SOAEs arise from the concentration of the traveling-wave energy around the inhomogeneity of $\gamma_{0,j}$~\cite{shera2003mammalian, manley2024conditions}. This effect is analogous to energy localization in defect-mode photonic band-gap lasers~\cite{painter1999two} or spatial gain localization in open optical cavities~\cite{andreasen2010modes}.

The simulation results are shown in Fig.~\ref{fig:Elliott}(a). In this simulation, we introduce a single localized perturbation of $\gamma_{0,j}$, producing one prominent SOAE peak. Amplitude sweeps at 3200~Hz and 3215~Hz are shown in Figs.~\ref{fig:Elliott}(c) and~\ref{fig:Elliott}(d), respectively. As in the Vilfan--Duke model, the sweeps reveal both AH and SNIC routes to entrainment. The evolution of the intrinsic peak amplitude differs between the models: in the Elliott model, the amplitude decreases more abruptly with increasing drive, rather than fading gradually.

Having tested the method on two theoretical models, we next examine whether the same spectral criteria can be applied to measurements from intact ears. We analyze two datasets: one obtained from a Tokay gecko (\textit{Gekko gecko}) and one from a human subject. The measurement procedures are described in the End Matter. In the mammalian cochlea, traveling-wave mechanics provide a route to global interactions across cochlear locations, as established by von B{\'e}k{\'e}sy~\cite{bekesy1947variation}. The Tokay gecko cochlea is comparatively short and is not expected to support an equivalent long traveling-wave process. Its SOAEs have instead been associated with interactions and synchronization among local oscillatory elements~\cite{manley1996spontaneous}. Thus, the two datasets allow us to examine entrainment signatures in systems that are plausibly influenced by the local and global mechanisms represented in our models~\cite{bergevin2008otoacoustic, bergevin2015salient}.

\begin{figure}
\includegraphics{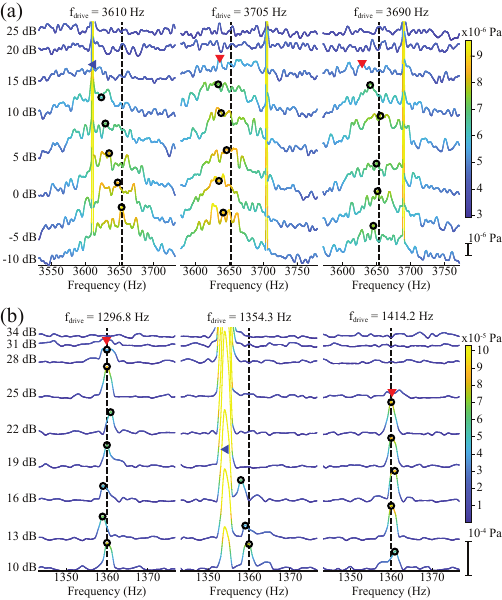}
\caption{\label{fig:Data}Each panel shows the Fourier spectra of EOAE measurements zoomed in to the frequency range around an SOAE peak, whose initial frequency is indicated by a vertical black dashed line. Panel (a) shows measurements from a Tokay gecko ear around the SOAE peak at $f_{\text{peak}} = 3653$~Hz analyzed in this study, while panel (b) shows the human ear measurements around the SOAE peak at $f_{\text{peak}} = 1360$~Hz. The open circles ($\circ$) mark the average frequency of the intrinsic peak at a given stimulus level, while the red (\textcolor{red}{$\blacktriangledown$}) and blue (\textcolor{blue}{$\blacktriangleleft$}) triangles mark the inferred AH and SNIC transition points, respectively. In all panels, the spectra are ordered from the lowest stimulus level to the highest stimulus level from the bottom to the top, spanning the range of $-10$ to 25~dB~SPL in steps of 5~dB for the gecko and 10 to 34~dB~SPL in steps of 3~dB for the human.}
\end{figure}

Figure~\ref{fig:Data} illustrates two distinct ways in which an intrinsic peak is lost as the stimulus level increases. In the gradual-fading case, the intrinsic peak decreases in amplitude while remaining separated from the stimulus-frequency component, which is the spectral signature expected for a supercritical AH transition. In the peak-merging case, the intrinsic peak is pulled toward the stimulus frequency and the detuning tends to zero at the transition, consistent with a SNIC.

The observation of both signatures in measurements with finite background and measurement noise supports the practical utility of tracking intrinsic peaks rather than relying on the stimulus-frequency component, which is most susceptible to acoustic contamination. The present measurements establish the feasibility of this analysis in intact ears.

In summary, we have presented an analytical framework for probing nonlinear dynamics in the auditory system through entrainment analysis of SOAEs. Our results furthermore indicate that, in the weak-driving limit, the entrainment signatures that characterize a single oscillator can persist when oscillators are coupled.

The spectral evolution identifies two distinct routes to entrainment: a supercritical AH transition is indicated by continuous decay of the intrinsic peak at finite detuning, whereas a SNIC transition is indicated by frequency pulling and vanishing detuning as the peak merges with the drive.

 By applying entrainment analysis to driven SOAEs, we are able to probe the underlying nonlinear dynamics and proximity to bifurcation points \textit{in vivo}, in multiple species. Specifically, we demonstrate signatures of the supercritical Hopf bifurcation in an intact human ear. By varying the driving frequency around the SOAE peak, we also identify spectral signatures associated with SNIC transitions. Because a SNIC locking region tends to surround the intrinsic SOAE peak, such transitions may also relate to the fine-scale threshold sensitivity reported near SOAE frequencies~\cite{smurzynski2001otoacoustic, lee2012stimulus}. Testing this possibility will require pairing entrainment maps with high-resolution threshold audiometry in the same ears. Furthermore, we observe the presence of both bifurcations in the Tokay gecko, suggesting that the same critical points characterize the dynamics of the two systems, despite very different morphological details of the hearing organs. Hence, our spectral analysis provides evidence that bifurcation-based descriptions are relevant to the collective dynamics of living, intact auditory systems and establishes entrainment mapping as a noninvasive experimental route for testing such descriptions.

\begin{acknowledgments}
The authors thank Geoffrey A. Manley for valuable discussions and comments on the manuscript.
\end{acknowledgments}

\bibliography{references}

\section*{End Matter}

\textit{Local (Vilfan--Duke) model.} Each active element obeys
\begin{equation}
\begin{split}
&\dot{z}_j = (\mu_j + i\omega_j)z_j - \alpha |z_j|^2z_j \\
& + (d_R + id_I)(z_{j+1} + z_{j-1} - 2z_j) + F_{\text{ext}}\sin(\omega_{\text{ext}}t),
\end{split}
\label{eq:Vilfan}
\end{equation}
where $z_j(t)$ is the complex oscillation amplitude of the $j$-th element, $\mu_j$ is its bifurcation parameter, and $\omega_j$ is its natural angular frequency. The parameter $\alpha>0$ describes the nonlinear damping, while $d_R$ and $d_I$ characterize the dissipative and reactive components of the coupling, respectively. Finally, $F_{\text{ext}}$ and $\omega_{\text{ext}}$ denote the amplitude and angular frequency of the external drive. This model is essentially a driven, one-dimensional discrete Ginzburg--Landau equation. The time-domain OAE is
\begin{equation}
    X(t) = \sum_{j=1}^N \Re\left[ z_j(t) \right].
\end{equation}
We consider $N=80$ elements with the control parameter $\mu_j=1$ for all $j$ and natural frequencies distributed according to
\begin{equation}
\omega_j = 2\pi f_1 \left(\frac{f_N}{f_1}\right)^{(j-1)/(N-1)},
\end{equation}
where $f_1=1~\mathrm{kHz}$ and $f_N=5~\mathrm{kHz}$. The geometric sequence approximates the tonotopic distribution observed \textit{in vivo}~\cite{manley1999reversed, koppl1995quantitative}. Both distributions are shown in Fig.~\ref{fig:Vilfan}(b). We set $\alpha=1$, $d_R=0.27$, and $d_I=-1.8$, which produces four prominent peaks in the resulting SOAE spectrum, as shown in Fig.~\ref{fig:Vilfan}(a).

\textit{Global cochlear (Elliott-type) model.} In this model, each active element $j$ represents a cochlear partition. It includes two masses, the basilar membrane and the tectorial membrane, whose displacements are represented by $x_j(t)$ and $y_j(t)$, respectively. These masses are coupled to the surrounding tissue and to each other~\cite{neely1986model}. Additionally, the basilar membrane is driven by the ``active pressure'' generated by outer hair cells, implemented via the undamping parameter $\gamma_{0,j}$, which multiplies the saturating nonlinearity $\gamma_j$ defined below. Finally, the basilar membrane is driven by the surrounding incompressible fluid, which mediates interactions among cochlear partitions and couples the cochlea to the passive stapes (oval-window) boundary, modeled as a simple harmonic oscillator. The global model contains $n=351$ discrete cochlear sections. Element $j=1$ represents the stapes boundary, while elements $j\in\{2,\ldots,351\}$ are micromechanical oscillators based on the Neely--Kim model~\cite{neely1986model}. All elements are coupled through the surrounding fluid~\cite{elliott2011fluid, reichenbach2014physics}; the model is closely related to the formulation discussed by Wit~\cite{wit2026time}. We write the equations in terms of the state vectors $\mathbf{x}=[x_1,\ldots,x_n]^T$ and $\mathbf{y}=[y_2,\ldots,y_n]^T$:
\begin{equation}
    \mathbf{Z}\ddot{\mathbf{x}} = \mathbf{f}_x(\mathbf{x},\dot{\mathbf{x}},\mathbf{y},\dot{\mathbf{y}},t),
\end{equation}
\begin{equation}
\begin{split}
\ddot{\mathbf{y}} = \frac{1}{M_2}
\big[&\mathbf{C}_3\odot\dot{\mathbf{x}}_{2:n}
+\mathbf{K}_3\odot\mathbf{x}_{2:n} \\
&-(\mathbf{C}_2+\mathbf{C}_3)\odot\dot{\mathbf{y}} -(\mathbf{K}_2+\mathbf{K}_3)\odot\mathbf{y}\big],
\end{split}
\end{equation}
where $\odot$ denotes element-wise multiplication and $\mathbf{Z}$ is the fluid-coupling matrix,
\begin{align}
\mathbf{Z} &=
\mathbf{I}_n-\alpha_{\mathrm{f}}\,\mathrm{diag}(\mathbf{M}_{\mathrm{inv}})
\mathbf{F}_{\mathrm{inv}},\\
\mathbf{M}_{\mathrm{inv}} &=
[1,1/M_1,1/M_1,\ldots,1/M_1]^T,\\
(\mathbf{F}_{\mathrm{inv}})_{ik} &=
-\min(n-i,n-k)-1.
\end{align}
The first element obeys the stapes boundary equation
\begin{equation}
f_{x,1}=-d_{\mathrm{s}}\omega_{\mathrm{s}}\dot{x}_1-\omega_{\mathrm{s}}^2x_1+
A_{\mathrm{ext}}\sin(\omega_{\mathrm{ext}}t),
\end{equation}
with $\omega_{\mathrm{s}}=2\pi\times1$~kHz and $d_{\mathrm{s}}=0.1$, and the remaining elements obey
\begin{equation}
\begin{split}
f_{x,j\geq2}=\frac{1}{M_1}\big[&
(g\gamma_{0,j}C_{4,j}\gamma_j-C_{1,j}-C_{3,j})\dot{x}_j\\
&+(g\gamma_{0,j}K_{4,j}\gamma_j-K_{1,j}-K_{3,j})x_j\\
&+(C_{3,j}-\gamma_{0,j}C_{4,j}\gamma_j)\dot{y}_j\\
&+(K_{3,j}-\gamma_{0,j}K_{4,j}\gamma_j)y_j\big].
\end{split}
\end{equation}
The nonlinear saturation factor is
\begin{equation}
\gamma_j(x_j,y_j)=1-\tanh\left[\left(\frac{x_j-y_j}{s_j}\right)^2\right],
\end{equation}
where the parameter $s_j$ is allowed to vary to represent the tonotopic distribution of hair cells in the cochlea, and $\gamma_j$ describes the saturating outer-hair-cell contribution. The introduction of the saturating nonlinearity can give rise to self-sustained oscillations, making this active element qualitatively similar to the one in the local model, with the undamping parameter $\gamma_{0,j}$ analogous to the control parameter $\mu_j$. The element-level critical value quoted for this parameterization is $\gamma_{0,\mathrm{crit}}=1.06$. For the globally oscillatory simulation, the control parameter is kept below this value at every location and is assigned a localized Gaussian perturbation centered at section $j=100$:
\begin{equation}
\gamma_{0,j}=\gamma_{\mathrm{base}}+
A_{\mathrm{kick}}\exp\left[-\frac{(j-100)^2}{2\sigma^2}\right],
\end{equation}
with $\gamma_{\mathrm{base}}=0.92$, $A_{\mathrm{kick}}=0.12$, and $\sigma=1$. The model output used as the SOAE signal is the displacement $x_1(t)$ of the stapes element.

\textit{Experimental data.} Experimental protocols for Tokay geckos were approved by the Animal Care and Use Committee of Chulalongkorn University (CU-ACUC, protocol no. 1923016). Tokay geckos (\textit{Gekko gecko}) were anesthetized by intraperitoneal injection of $25~\mathrm{mg/kg}$ thiopental and $25~\mathrm{mg/kg}$ tiletamine--zolazepam (Zoletil). A heating pad was used to maintain body temperature, with oral temperature maintained at $24.5\pm0.2~^{\circ}\mathrm{C}$.

Measurements were performed in a sound-attenuating chamber. Sound pressure was recorded using an ER-10B+ probe microphone (Etymotic Research, Elk Grove Village, IL), while pure-tone stimuli were delivered through an MF1 speaker (Tucker-Davis Technologies, TDT) acoustically coupled to the microphone probe. The probe was fitted with a 20-mm-long plastic coupler, whose opening was sealed around the animal's external ear opening using petroleum jelly. Stimuli were 20-s tones presented at levels from $-10$ to 25~dB~SPL in 5-dB steps. A calibration function relating command voltage to measured sound-pressure level was fitted over approximately 10--80~dB~SPL. Stimulus levels below this range were obtained using the fitted calibration together with additional attenuation provided by a stereo amplifier (SA1, TDT); the resulting levels were calculated from the calibrated output and the amplifier attenuation. Sound-pressure signals were digitized at 50~kHz using an NI PCIe-6353 data acquisition board (National Instruments).

The human data were collected as part of the study by Manley and van Dijk~\cite{manley2016frequency}, where the full experimental protocol is described. Measurements were performed in a quiet environment with awake, normal-hearing young adults whose audiometric thresholds were better than 20~dB~HL. Ear-canal sound was recorded using an Etymotic ER10B microphone, while pure-tone stimuli were delivered through an Etymotic ER2 insert earphone coupled to the microphone probe. The probe remained in the ear canal throughout each session. Both channels were recorded using a 24-bit AD/DA converter. Stimuli were 1.2-s tones with 10-ms cosine onset and offset ramps, presented in quasi-random order at levels from 10 to 70~dB~SPL in 3-dB steps and at frequencies from 0.5 to 10~kHz in 1/16-octave steps. Each tone was embedded in a recording that began 150~ms before tone onset and ended 150~ms after tone offset. The study was approved by the Medical Ethics Committee of the University Medical Center Groningen, conducted in accordance with the Declaration of Helsinki, and all participants provided written informed consent.

\textit{Spectral analysis.} For the human data, each trace in Fig.~\ref{fig:Data}(b) is the single-sided amplitude spectrum of the central 1-s segment of a recording, which lies within the steady-state portion of the tone and excludes the onset and offset ramps; the segment was mean-subtracted and Hann-windowed before the fast Fourier transform (1-Hz resolution). For the gecko data, each recording was divided into consecutive segments, one per stimulus level. After linear interpolation over transient artifacts and band-pass filtering (fourth-order zero-phase Butterworth filter, 2--5~kHz), the stimulus tone was estimated by a least-squares sinusoidal fit at the driving frequency and subtracted. The power spectrum of the residual was estimated by Welch's method (1/3-s Hann windows, 50\% overlap, ${\approx}3$-Hz resolution), the fitted tone power was added back at the driving-frequency bin, and the square root was taken. In both datasets, the frequency of the intrinsic peak (open circles in Fig.~\ref{fig:Data}) was estimated by a Gaussian fit to the largest spectral peak outside a narrow band around the driving frequency.

\end{document}